\documentclass[aps,prd,preprint,notitlepage,tightenlines,11pt,superscriptaddress,longbibliography,a4paper]{revtex4-2}
\usepackage{amsmath,amssymb,mathtools,booktabs,array,microtype,mathrsfs}
\usepackage{tikz,pgfplots,placeins,needspace}
\pgfplotsset{compat=1.18}
\usepackage[hidelinks,pdfauthor={Jun Peng and Xing-Hui Feng},pdftitle={Universal Master Equations for Schwarzschild Perturbations in Parity-Violating Curvature EFTs}]{hyperref}
\allowdisplaybreaks[2]
\newcommand{\dd}{\mathrm d}\newcommand{\eps}{\epsilon}\newcommand{\calL}{\mathcal L}\newcommand{\calC}{\mathcal C}
\begin{document}
\title{\texorpdfstring{Universal Master Equations for Schwarzschild\\ Perturbations in Parity-Violating Curvature EFTs}{Universal Master Equations for Schwarzschild Perturbations in Parity-Violating Curvature EFTs}}
\author{Jun Peng}
\email{junpeng@bjut.edu.cn}
\affiliation{School of Physics and Optoelectronic Engineering, Beijing University of Technology, Beijing 100124, China}
\author{Xing-Hui Feng}
\email{xhfeng@tju.edu.cn}
\affiliation{Center for Joint Quantum Studies and Department of Physics, School of Science, Tianjin University, Tianjin 300350, China}
\date{December 8, 2026}
\begin{abstract}
We derive coupled master equations for axial and polar perturbations of Schwarzschild black holes in four-dimensional vacuum effective field theories of gravity with arbitrary polynomial curvature interactions and no covariant derivatives of curvature. To first order in the higher-curvature couplings, the linear perturbation problem is governed by five radial response functions: three parity-even functions determining the background and diagonal operators, and two parity-odd functions determining the mixed quadratic action. The explicit order-reduced coupling operators are valid for all multipoles $\ell\geq2$ and reproduce known quasinormal-mode shifts in cubic and quartic curvature theories. A quintic curvature interaction induces axial--polar mixing and splits the quasinormal-mode doublet even though its effective Pontryagin coefficient vanishes.
\end{abstract}
\makeatletter
\let\pv@preprintstyle\preprintsty@sw
\@booleanfalse\preprintsty@sw
\maketitle
\let\preprintsty@sw\pv@preprintstyle
\makeatother

\setlength{\jot}{2.5pt}
\setlength{\abovedisplayskip}{8pt plus 2pt minus 3pt}
\setlength{\belowdisplayskip}{8pt plus 2pt minus 3pt}
\setlength{\abovedisplayshortskip}{3pt plus 2pt minus 1pt}
\setlength{\belowdisplayshortskip}{5pt plus 2pt minus 2pt}

\section{Introduction}
In general relativity (GR), gravitational perturbations of Schwarzschild black holes separate into axial and polar sectors, governed by the Regge--Wheeler and Zerilli equations, respectively \cite{rw,zerilli}. Despite their different potentials, these equations have the same ordinary quasinormal-mode (QNM) spectrum \cite{chandra}. This degeneracy provides a natural setting in which to study higher-curvature interactions in the effective field theory (EFT) of gravity \cite{endlich,ruhdorfer}. Parity-odd curvature terms couple the two sectors while leaving the spherical background unchanged at first order in the EFT couplings.

Black-hole backgrounds and perturbation equations have been obtained for a number of low-order curvature interactions \cite{cardoso,derham}. For six- and eight-derivative curvature EFTs, the axial--polar coupling lifts the Schwarzschild QNM degeneracy at first order \cite{cano22}. Once the diagonal and coupling operators are known, parametrized perturbation theory provides the corresponding frequency shifts \cite{cardoso19,mcmanus}. Conversely, QNM data have been used to reconstruct the potential and couplings or to constrain the potential near the light ring \cite{volkel22a,volkel22b}. The perturbations considered here are purely gravitational, in contrast to dynamical Chern--Simons gravity, in which an additional scalar couples to the axial metric perturbation \cite{dcs}.

Modified and universal Teukolsky equations provide a complementary framework for black-hole perturbations beyond GR \cite{liteuk,univteuk}. Applications to higher-derivative theories include the computation of QNM frequencies and parity-mixing tidal response coefficients \cite{cano23,cano24,canolove}. Related work has addressed eikonal isospectrality and its relation to birefringence \cite{canodavid}, QNM overtones and excitation factors \cite{silva24,silva26,nakashi26}, and gravitational radiation from binaries \cite{waveforms26}. A useful complement to these approaches is an explicit map from a general curvature action to the radial perturbation operators.

The Schwarzschild QNM spectrum does not in general distinguish all parity-preserving curvature interactions \cite{ringdown26}. As shown in Ref.~\cite{baseline}, only three radial response functions enter the background and the diagonal perturbation equations for arbitrary parity-even curvature polynomials. Here we extend that construction to parity-odd interactions. The Weyl tensor on Schwarzschild has a degenerate angular eigenplane, and the odd part of the quadratic action is specified by two radial functions: an effective Pontryagin coefficient and a coupling between trace-free Weyl perturbations in that eigenplane. Varying this action and reducing the order of the field equations yields the explicit axial--polar coupling operators, in the same master-field normalization as Ref.~\cite{baseline}. The radial operators are independent of the curvature degree; only the response profiles depend on the choice of action. Since potentials depend on the choice of master variable \cite{darboux}, we test the equations against known cubic and quartic QNM shifts. A quintic interaction illustrates the second parity-odd response in isolation.

The paper is organized as follows. Section~\ref{sec:responses} introduces the curvature response functions and the spherical background. We derive the parity-odd quadratic action in Sec.~\ref{sec:background} and the coupled master equations in Sec.~\ref{sec:master}. Section~\ref{sec:equiv} establishes their boundary conditions and relation to the metric perturbations. The QNM calculation and examples are presented in Sec.~\ref{sec:qnm}, followed by conclusions in Sec.~\ref{sec:conclusions}. Appendices~\ref{app:action}--\ref{app:cross} give the curvature variations, diagonal potentials and field transformations, and explicit coupling coefficients.

\section{Curvature EFTs on the Schwarzschild background}\label{sec:responses}
\subsection{Theory and conventions}
Consider a four-dimensional vacuum EFT with zero cosmological constant and an asymptotically flat black-hole branch,
\begin{equation} S=\frac{1}{16\pi G}\int \dd^4x\sqrt{-g}\,[R+\eps F(R_{abcd})].\end{equation}
The real scalar polynomial $F$ contains curvature interactions of degree at least two and can include dual curvature contractions, but no independent covariant derivatives of curvature. We retain only the first order in the EFT couplings, select the branch continuously connected to GR, and keep the ADM mass and asymptotic time normalization fixed. 

At the order considered, Ricci-dependent interactions can be removed by a metric redefinition \cite{ruhdorfer,baseline,criado19}. The difference $F(R_{abcd})-F(C_{abcd})=G_{ab}\mathcal K^{ab}$, with $G_{ab}$ the Einstein tensor and $\mathcal K^{ab}$ a symmetric local curvature polynomial, contains at least one Ricci contraction in each term and is removed at first order by the local inverse-metric redefinition $g^{ab}\mapsto g^{ab}-\eps\mathcal K^{ab}$ in the Einstein--Hilbert action, up to a boundary term. We use the regular, asymptotically normalized field convention of Ref.~\cite{baseline}. Asymptotic flatness excludes a constant term in the representative.

We use dimensionless mass units, $r=r_{\rm phys}/M$, $t=t_{\rm phys}/M$, $\omega=M\omega_{\rm phys}$ and $u=r^{-3}$, with $M$ the ADM mass. The coefficient of a curvature operator of degree $N$ is divided by $M^{2N-2}$. Primes denote $\dd/\dd r$ and dots denote $\partial_t$. The EFT expansion is performed at fixed multipole and frequency within its regime of validity.

We use signature $(-+++)$ and $R^a{}_{bcd}=2\partial_{[c}\Gamma^a{}_{d]b}+2\Gamma^a{}_{[c|e|}\Gamma^e{}_{d]b}$. For a unit timelike vector $e_0^a$, define the spatial tensors $\mathscr E_{ab}=C_{acbd}e_0^ce_0^d$ and $\mathscr B_{ab}=({}^*C)_{acbd}e_0^ce_0^d$, where ${}^*C_{abcd}=\tfrac12\varepsilon_{ab}{}^{ef}C_{efcd}$. We choose the four-dimensional orientation $\varepsilon_{tr\zeta\phi}=+\sqrt{-g}$ with $\zeta=\cos\theta$; the unit sphere has $\epsilon_{\theta\phi}=+\sin\theta$. Reversing the four-dimensional orientation reverses the odd invariants. In a spatial orthonormal frame $\mathscr W=\mathscr E+i\mathscr B$ is symmetric and trace free. The quadratic and cubic complex Weyl invariants are standard in the algebraic description of curvature \cite{zakhary}. In our normalization they are
\begin{equation} I=\operatorname{tr}\mathscr W^2=X+iP,\qquad J=\operatorname{tr}\mathscr W^3=Y+iQ.\end{equation}
Equivalently, with the stated dual convention,
\begin{alignat}{2}
 C_{abcd}C^{abcd}&=8X,& \qquad C_{abcd}({}^*C)^{abcd}&=8P,\\
 C_{ab}{}^{cd}C_{cd}{}^{ef}C_{ef}{}^{ab}&=-16Y,&
 \qquad C_{ab}{}^{cd}C_{cd}{}^{ef}({}^*C)_{ef}{}^{ab}&=-16Q.
 \label{eq:curvnorm}
\end{alignat}
In the self-dual and anti-self-dual bivector spaces, the Weyl operator (with a factor $1/2$ in its action on two-forms) has eigenvalues given by $-\mathscr W$ and $-\overline{\mathscr W}$. These complex-conjugate operators are three-dimensional and trace free. The Cayley--Hamilton identity reduces their higher traces to quadratic and cubic traces, while contractions of the two duality sectors give products of their invariants. Thus any real polynomial Weyl invariant can be written as $F(X,Y,P,Q)$.

\subsection{Curvature response functions}
Schwarzschild has $\mathscr W=u\operatorname{diag}(-2,1,1)$ and $(X,Y,P,Q)=(6u^2,-6u^3,0,0)$. Split $F=F_{\rm e}+F_{\rm o}$ according to simultaneous reversal $(P,Q)\mapsto(-P,-Q)$. Here $|_0$ denotes evaluation at $(6u^2,-6u^3,0,0)$, and subscripts of $F$ denote partial derivatives with respect to its invariant arguments. A comma followed by $u$ denotes differentiation along the background curve. The three parity-even responses of Ref.~\cite{baseline} are
\begin{align}F_0(u)&=F(6u^2,-6u^3,0,0),\qquad\tau(u)=9uF_Y|_0,\\
\mu(u)&=\tau+72u^2 F_{PP}|_0-216u^3 F_{PQ}|_0+162u^4 F_{QQ}|_0.
\end{align}
For the odd part of the action we introduce two additional responses,
\begin{equation}\boxed{\eta=F_P|_0-\frac32uF_Q|_0,\qquad \gamma=\frac92uF_Q|_0.}\end{equation}
Near the Schwarzschild background the Weyl eigenvalues can be written as $(-2v,v+w,v-w)$, with $v=v_R+iv_I$ and $\mathsf z=w^2=\mathsf z_R+i\mathsf z_I$. The invariant expressions $I=6v^2+2\mathsf z$ and $J=-6v^3+6v\mathsf z$ are well defined even at degeneracy. For a metric perturbation of order $h$, $v_R=u+O(h)$, $v_I=O(h)$ and $\mathsf z=O(h^2)$. The parity-even expansion and representative are established in Eqs.~(II.3)--(II.11) of Ref.~\cite{baseline}. The odd invariants through quadratic order are
\begin{equation}
 P=12v_Rv_I+2\mathsf z_I,\qquad Q=-18v_R^2v_I+6v_R\mathsf z_I+O(h^3).
\end{equation}
The first equality is exact. Only terms linear in $P,Q$ in the odd polynomial can contribute at this order in the perturbations. Their expansion is
\begin{equation}F_{\rm o}=12v_R\eta(v_R)v_I+2[\eta(v_R)+\gamma(v_R)]\mathsf z_I+O(h^3).\end{equation}
The Weyl discriminant obeys
\begin{equation}
 I^3-6J^2=8\mathsf z(9v^2-\mathsf z)^2=648u^4\mathsf z+O(h^3)
 \label{eq:weyl_discriminant}
\end{equation}
Its real and imaginary parts describe the splitting of the degenerate eigenvalues. The even representative of Ref.~\cite{baseline}, the odd expansion and Eq.~\eqref{eq:weyl_discriminant} give, with $q=\sqrt{X/6}$,
\begin{equation}
F_{\rm rep}={}F_0(q)+\frac{\mu(q)}{144q^2}P^2+\frac{\tau(q)}{648q^4}\operatorname{Re}(I^3-6J^2) +\eta(q)P+\frac{\gamma(q)}{324q^4}\operatorname{Im}(I^3-6J^2).
\end{equation}
This representative gives the quadratic expansion at finite $r$ on Schwarzschild, where $X>0$. The parity-odd contribution to the field equations vanishes on the spherical background: a rotationally invariant symmetric rank-two tensor on this background is parity even, whereas the variation of a pseudoscalar interaction changes sign under the spatial parity isometry. The first variation therefore vanishes for compactly supported metric perturbations. At quadratic order the odd action couples axial and polar harmonics with the same $(\ell,m)$, leaving the diagonal operators unchanged.
For a homogeneous curvature polynomial of degree $N$, both odd profiles scale as $u^{N-2}$. The quadratic interaction $P$ is topological, and the two odd responses can first be varied independently at fixed curvature degree at quintic order, through $YP$ and $XQ$.

\subsection{Static spherical solution}
Since only $F_0$ contributes to the background equations, we use the static spherical solution of Sec.~III of Ref.~\cite{baseline}. Set $f=1-2/r$ and write $A=f+\eps(b_1+2f\delta_1)$, $B=f+\eps b_1$ in the line element $-A\dd t^2+B^{-1}\dd r^2+r^2\dd\Omega^2$, and set $\mathcal G=\sqrt{AB}$. Define
\begin{equation}\varphi=\frac{F_{0,u}}{96u},\qquad U_0=\frac{uF_{0,u}}2-F_0.\end{equation}
The background equations and boundary conditions are
\begin{align} b_1'&=-b_1/r-rU_0/2-8ru\left[f\varphi''+(f'/2-f/r)\varphi'\right],\\
\delta_1'&=4ru\varphi'',\qquad rb_1\to0,\quad\delta_1\to0\quad(r\to\infty).
\end{align}
\section{Parity-odd quadratic action}\label{sec:background}
\subsection{Metric perturbations}
We now derive the mixed quadratic action on the zeroth-order Schwarzschild geometry. For $\ell\geq2$, let $j=\ell(\ell+1)$ and $L=j-2$. Use a real scalar harmonic $\mathcal Y=Y_{\ell m}$ with $\int\mathcal Y^2\dd\Omega=1$ and $X_A=-\epsilon_A{}^B\nabla_B\mathcal Y$, where $\nabla_A$ is the covariant derivative on the unit sphere. Indices $a,b$ refer to the orbit space $(t,r)$, and $A,B$ to the unit sphere with metric $\Omega_{AB}$. In Regge--Wheeler (RW) gauge the even perturbations are $h_{tt}=fH_0\mathcal Y$, $h_{tr}=H_1\mathcal Y$, $h_{rr}=H_2\mathcal Y/f$, $h_{AB}=r^2K\Omega_{AB}\mathcal Y$, and the odd perturbations are $h_{aA}=h_aX_A$. Set
\begin{equation} E_o=h_t'-\dot h_r-2h_t/r,\quad A_o=\dot h_t/f+fh_r',\quad B_o=\dot h_r+h_t'-(f'/f)h_t.\end{equation}
Write $g=\bar g+\lambda_e h_e+\lambda_o h_o$ and denote the coefficient of $\lambda_e\lambda_o$ by $[\ ]_{eo}$. We omit the common factor $\eps/(16\pi G)$ in the mixed curvature action. The contributions proportional to $\eta$ and $\gamma$ are evaluated separately, with independent metric amplitudes throughout the variation.

The angular projection uses the unit-sphere trace-free tensors $\mathcal Y_{AB}=\nabla_A\nabla_B\mathcal Y+(j/2)\Omega_{AB}\mathcal Y$, $X_{AB}=\nabla_{(A}X_{B)}$. The angular integrals are $\int X_AX^A\dd\Omega=j$ and $\int\mathcal Y_{AB}\mathcal Y^{AB}\dd\Omega=\int X_{AB}X^{AB}\dd\Omega=jL/2$. By rotational invariance the integrated bilinear is diagonal in the harmonic labels and is fixed by $m=0$. In this sector $\mathcal Y=\sqrt{(2\ell+1)/(4\pi)}\,\mathsf P_\ell(\zeta)$, with $\mathsf P_\ell$ the Legendre polynomial, and $X_\phi=-(1-\zeta^2)\partial_\zeta\mathcal Y$. In particular,
\begin{equation}
 \partial_\zeta\big[(1-\zeta^2)\partial_\zeta\mathcal Y\big]=-j\mathcal Y.\label{eq:legendre}
\end{equation}

\subsection{Radial Pontryagin response}
The contribution of $\eta(q)P$ follows from the topological character of the Pontryagin density. Denote the first and mixed connection variations $\mathcal A_i=\delta_i\Gamma$ ($i=e,o$) and $\mathcal A_{eo}=[\Gamma]_{eo}$ as matrix-valued one-forms. With $D_0$ the exterior covariant derivative of the background connection, $\delta_i\mathcal R=D_0\mathcal A_i$; their explicit metric expressions and the mixed curvature variation are given in Appendix~\ref{app:action}.
In our conventions $\sqrt{-g}P\,\dd t\wedge\dd r\wedge\dd\zeta\wedge\dd\phi=\tfrac14\operatorname{tr}(\mathcal R\wedge\mathcal R)$. This density is the same for Weyl and Riemann. The transgression identity is
\begin{align}
 [\operatorname{tr}(\mathcal R\wedge\mathcal R)]_{eo}&=\dd\mathcal J_{eo},\\
 \mathcal J_{eo}&=\operatorname{tr}(2\mathcal A_{eo}\wedge\bar{\mathcal R}+\mathcal A_e\wedge D_0\mathcal A_o+\mathcal A_o\wedge D_0\mathcal A_e).\label{eq:pontryagin_current}
\end{align}
This follows from the mixed curvature variation in Appendix~\ref{app:action}, the Bianchi identity $D_0\bar{\mathcal R}=0$ and cyclicity of the trace. Since $P$ vanishes on the background, its even first variation vanishes by parity, and $\delta_o X=0$, the entire mixed contribution of $\eta(q)P$ is
\begin{equation}
 S_\eta^{(2)}=\int\left[\frac{\eta}{4}\dd\mathcal J_{eo}+\delta_e\eta\,\delta_o(\sqrt{-g}P)\,\dd^4x\right].
\end{equation}
Since $\delta_e q=\delta_e X/(12u)$, with $u'=-3/r^4$, $\delta_e\eta=-r^7\eta'\delta_e X/36$. Integration by parts of the Pontryagin term gives
\begin{equation}\label{eq:weighted}
 S_\eta^{(2)}=\int\dd t\dd r\dd\zeta\dd\phi\;\eta'\left[\tfrac14\mathcal J_{eo,t\zeta\phi}-\frac{r^7}{36}\delta_e X\,\delta_o(\sqrt{-g}P)\right].
\end{equation}
The sign of the connection term follows from $-\dd r\wedge\dd t=\dd t\wedge\dd r$.
The connection variations and curvature contractions in Appendix~\ref{app:action} give the harmonic expressions
\begin{equation}
 \delta_o(\sqrt{-g}P)=-\frac{3j}{r^3} E_o\mathcal Y,\qquad \delta_e X=\mathcal X_e\mathcal Y,\label{eq:PXlinear}
\end{equation}
The first expression is the density in the oriented coordinates $(t,r,\zeta,\phi)$, and the explicit scalar amplitude $\mathcal X_e$ is given in Eq.~\eqref{eq:Xe}. The second term of the square bracket in Eq.~\eqref{eq:weighted} therefore gives $j r^4\mathcal X_e E_o/12$ after angular integration.

In the connection term, time integration pairs Fourier components of opposite frequencies, so $\partial_t h_e=s h_e$ and $\partial_t h_o=-s h_o$, with $s=-i\omega$ in the convention $e^{-i\omega t}$. Write $\mathcal Y_\zeta=\partial_\zeta\mathcal Y$. The cyclic trace in Eq.~\eqref{eq:pontryagin_current} takes the form
\begin{equation}
 \tfrac14\mathcal J_{eo,t\zeta\phi}=\mathcal J_0\mathcal Y^2+\mathcal J_1\zeta\mathcal Y\mathcal Y_\zeta+(\mathcal J_2+\mathcal J_3\zeta^2)\mathcal Y_\zeta^2.\label{eq:Jangular}
\end{equation}
The connection variations give the radial identities
\begin{align}
 \mathcal J_2+\mathcal J_3&=\frac{H_0 h_t-fH_1h_r}{4r^2},\qquad \mathcal J_1=-j(\mathcal J_2+\mathcal J_3),\label{eq:Jradial_start}\\
 \mathcal J_0+\tfrac j2(\mathcal J_2-\mathcal J_3)&=j\left[\mathcal U_J E_o+\frac{L}{4r^2}\big((H_0+K)h_t-fH_1h_r\big)\right],\\
 4\mathcal U_J&=f(H_0'+K')-sH_1-\frac{r-3}{r^2}(H_0+H_2).\label{eq:UJ}
\end{align}
Using Eq.~\eqref{eq:legendre}, the integrand differs from $[\mathcal J_0+j(\mathcal J_2-\mathcal J_3)/2]\mathcal Y^2$ only by the angular total derivative in Eq.~\eqref{eq:Jtotal}. Its integral vanishes for arbitrary radial weight $\eta'(r)$.
Combining the two terms in Eq.~\eqref{eq:weighted} after angular integration, and restoring $\dot H_1$ in Eq.~\eqref{eq:UJ}, we obtain
\begin{align}
 \mathcal U&=\frac{r^4}{12}\mathcal X_e+\mathcal U_J,\label{eq:Usplit}\\
 S_\eta^{(2)}&=j\int\dd t\dd r\;\eta'\left[\mathcal U E_o+\frac{L}{4r^2}((H_0+K)h_t-fH_1h_r)\right].\label{eq:etaprojection}
\end{align}
\subsection{Trace-free Weyl response}
Unlike the Pontryagin term, the $\gamma$ contribution is already quadratic in the perturbations. It is determined by the trace-free angular parts of the linear electric and magnetic Weyl tensors. Hats denote their projections onto the degenerate angular eigenplane in an orthonormal frame; the harmonic tensors are expressed in a unit-sphere orthonormal frame. For an angular symmetric trace-free (STF) tensor $\mathcal S$ write $(\star_2\mathcal S)_{AB}=\epsilon_{(A}{}^C \mathcal S_{B)C}$, so $X_{AB}=-\star_2\mathcal Y_{AB}$ and $\star_2X_{AB}=\mathcal Y_{AB}$. In the orientation of Sec.~\ref{sec:responses} the restricted magnetic tensor is the angular rotation of the mixed radial-time Weyl block. The trace-free mixed Riemann components with orbit indices $a,b$ and angular indices $A,B$ have even part $-\tfrac12 \mathfrak h^{(e)}_{ab}\mathcal Y_{AB}$ (here $\mathfrak h^{(e)}_{ab}$ denotes the orbit amplitude without its harmonic) and odd part $\nabla^{(2)}_{(a}h_{b)}X_{AB}$, where $\nabla^{(2)}$ is the Schwarzschild orbit covariant derivative.

The even angular trace and radial warp terms do not contribute to these STF components. After the Ricci subtraction in Eq.~\eqref{eq:deltaC}, the angular electric tensor is the half sum of the orthonormal time-time and radial-radial STF blocks, and the magnetic tensor follows by applying $\star_2$ to the radial-time block:
\begin{alignat}{2}\label{eq:screen}
 \widehat{\mathscr E}_e&=-\frac{H_0+H_2}{4r^2}\mathcal Y_{AB}, &
 \qquad \widehat{\mathscr B}_e&=\frac{H_1}{2r^2}X_{AB},\\
 \widehat{\mathscr E}_o&=\frac{A_o}{2r^2}X_{AB}, &
 \qquad \widehat{\mathscr B}_o&=\frac{B_o}{2r^2}\mathcal Y_{AB}.
\end{alignat}
For example the odd radial-time STF curvature block contains $\nabla^{(2)}_{(r}h_{t)}=\tfrac12(h_t'+\dot h_r-f'h_t/f)=B_o/2$, while the sum of its time-time and radial-radial blocks contains $\dot h_t/f+fh_r'=A_o$; the connection terms cancel in this sum. The $r^{-2}$ factors convert the angular tensors to physical frame components. First-order changes of the adapted tetrad multiply an isotropic angular background block or mix distinct eigenplanes, and hence do not change its angular trace-free restriction.

By degenerate perturbation theory for the Weyl matrix, $\mathsf z=\tfrac12\operatorname{tr}[(\delta\mathscr W_{\rm TF})^2]+O(h^3)$. Consequently
\begin{align}
 (\mathsf z_I)_{eo}&=\operatorname{tr}(\widehat{\mathscr E}_e\widehat{\mathscr B}_o+\widehat{\mathscr E}_o\widehat{\mathscr B}_e)\\
 &=-\frac{(H_0+H_2)B_o}{8r^4}\mathcal Y_{AB}\mathcal Y^{AB}+\frac{H_1 A_o}{4r^4}X_{AB}X^{AB}.
\end{align}
The background volume factor is $r^2\dd t\dd r\dd\Omega$, so angular integration gives
\begin{equation}
 S_\gamma^{(2)}=2\int\dd^4x\sqrt{-\bar g}\,\gamma(\mathsf z_I)_{eo}=\int\dd t\dd r\,\frac{\gamma jL}{8r^2}[2H_1A_o-(H_0+H_2)B_o].\label{eq:gammaprojection}
\end{equation}
Combining the two contributions, the mixed quadratic action is
\begin{equation}
 S_{\rm o}^{(2)}=S_\eta^{(2)}+S_\gamma^{(2)}.\label{eq:action}
\end{equation}
For a constant $\eta$ with $\gamma=0$ the entire bulk action and all source components vanish, as required by the Pontryagin identity. Both contributions are off shell: in particular, the vacuum relation $H_0=H_2$ must not be imposed before variation. The even quadratic action is given in Ref.~\cite{baseline}. Together, the two actions determine the coupled perturbation equations.

\section{Coupled gravitational master equations}\label{sec:master}
\subsection{Master variables and diagonal operators}
Let $n=L/2$ and $d=nr+3$. At zeroth EFT order the propagating axial and polar degrees of freedom are described by the Cunningham--Price--Moncrief (CPM) and Zerilli master fields, respectively \cite{moncrief,mp}. In RW gauge their definitions are
\begin{equation}
 \Psi_-=\frac{2r}{L}E_o,\qquad
 \Psi_+=\frac{r}{n+1}\left[K+\frac{rf}{d}(H_2-rK')\right].
 \label{eq:master_definition}
\end{equation}
The GR potentials are
\begin{equation}V_{-,0}=f\left(\frac{j}{r^2}-\frac{6}{r^3}\right),\quad V_{+,0}=\frac{2f[n^2(n+1)r^3+3n^2r^2+9nr+9]}{r^3d^2}.\end{equation}
Define the GR and corrected tortoise coordinates by $\dd r_*/\dd r=f^{-1}$ and $\dd x/\dd r=\mathcal G^{-1}$, respectively, and set
\begin{equation}
 D=f\partial_r=\partial_{r_*},\qquad \mathcal L_\pm=D^2+\omega^2-V_{\pm,0},\qquad D_{\mathcal G}=\mathcal G\partial_r=\partial_x.
\end{equation}
Let $U_{+,0}=V_{+,0}/f$. In the corrected coordinate the diagonal canonical potentials of Ref.~\cite{baseline}, Eqs.~(V.2)--(V.5), are
\begin{align}\widehat V_-&=\frac{LA}{r^2}+\frac{2AB}{r^2}-\frac{(AB)'}{2r}+\eps\left(\mathcal U_-[\varphi]-\frac{fjL}{8r^4}\mu+\mathcal T_-[\tau]\right),\\
\widehat V_+&=\mathcal G U_{+,0}+\eps f\left(C_b b_1+U_{+,0}\delta_1+C_U U_0+\sum_{k=1}^4 C_k\varphi^{(k)}\right)+\eps\mathcal T_+[\tau],\label{eq:polar_potential}\\
\mathcal U_-[\varphi]&=-\frac{8f(r^2-10r+18)}{r^5}\varphi'+\frac{8f(r^2-8r+13)}{r^4}\varphi''-\frac{4f^2(r-4)}{r^2}\varphi'''+f^3\varphi^{(4)}.
\end{align}
The coefficients $C_b,C_U,C_k$ are recorded in Appendix~\ref{app:diag}. For the radiative contribution define $\sigma_-=-1,\sigma_+=1$, $\rho_-=1/r,\rho_+=n/d$, and
\begin{align}z_\pm&=f\rho_\pm-f'/2,\quad w_\pm=\frac{\sigma_\pm\tau}{8f},\quad a_{\tau,\pm}=\frac{\sigma_\pm}{8}(2\rho_\pm\tau-\tau'),\\
k_\pm&=2z_\pm a_{\tau,\pm}-\frac{\sigma_\pm}{4}\tau z_\pm',\label{eq:kregular}\\
\mathcal T_\pm&=-w_\pm V_{\pm,0}^2+(k_\pm-2Da_{\tau,\pm})V_{\pm,0}-a_{\tau,\pm}DV_{\pm,0}-\tfrac12D^2k_\pm+\tfrac12D^3a_{\tau,\pm}.
\end{align}
The regular form of $k_\pm$ in Eq.~\eqref{eq:kregular} is Eq.~(IV.44) of Ref.~\cite{baseline}. All products are retained only through first EFT order.

\subsection{Effective sources and master projections}\label{sec:source}
Let $\mathscr H^{\rm o}_{\mu\nu}$ denote the parity-odd curvature contribution to the metric field equations. Diffeomorphism invariance gives $\nabla^\mu\mathscr H^{\rm o}_{\mu\nu}\equiv0$. Since $\overline{\mathscr H}^{\rm o}_{\mu\nu}=0$ on Schwarzschild, varying this identity and using covariance under an infinitesimal diffeomorphism generated by $\xi^\mu$ gives
\begin{equation}
 \bar\nabla^\mu\delta\mathscr H^{\rm o}_{\mu\nu}[h]=0,\qquad
 \delta\mathscr H^{\rm o}_{\mu\nu}[\mathcal L_\xi\bar g]=\mathcal L_\xi\overline{\mathscr H}^{\rm o}_{\mu\nu}=0.
 \label{eq:oddward}
\end{equation}
These off-shell identities ensure that the source components not obtained by variation in RW gauge follow from the GR source conservation equations.
The odd and even source components follow from varying the mixed action \eqref{eq:action}, with its two contributions given by Eqs.~\eqref{eq:etaprojection} and \eqref{eq:gammaprojection}. Define $\alpha=\eta'$, $c_e=jL\alpha/(4r^2)$, $c_o=jL\gamma/(8r^2)$ and write $\mathcal U=\sum_h\mathscr U_h h$ with $h\in\{H_0,H_1,H_2,K\}$. The superscript $T$ below denotes the formal transpose in $\dd t\dd r$, with no complex conjugation (it reverses the Fourier frequency). Integrating the variations of $E_o$, $A_o$ and $B_o$ by parts gives the odd source components, normalized as $\mathcal P^a=j^{-1}\delta S^{(2)}_{\rm o}/\delta h_a$:
\begin{align}\mathcal P^t&=-(\alpha\mathcal U)'-2\alpha\mathcal U/r+\alpha L(H_0+K)/(4r^2)\nonumber\\*
&\quad{}+j^{-1}\left[-2c_o\dot H_1/f+(c_o(H_0+H_2))'+c_o(f'/f)(H_0+H_2)\right],\\
\mathcal P^r&=\alpha\dot{\mathcal U}-\alpha fLH_1/(4r^2)+j^{-1}\left[-(2c_ofH_1)'+c_o(\dot H_0+\dot H_2)\right].\label{eq:odd_radial_source}
\end{align}
With $W_e=j\alpha E_o$, the variations with respect to the even amplitudes are
\begin{alignat}{2}E_{H_0}&=\mathscr U_{H_0}^{T}W_e+c_eh_t-c_oB_o,& \qquad E_{H_2}&=\mathscr U_{H_2}^{T}W_e-c_oB_o,\\
E_{H_1}&=\mathscr U_{H_1}^{T}W_e-fc_eh_r+2c_oA_o,& \qquad E_K&=\mathscr U_K^{T}W_e+c_eh_t.
\end{alignat}
The orbit and angular sources in the Martel--Poisson convention \cite{mp} are
\begin{equation}
\begin{aligned}
\mathcal Q^{tt}&=\frac{E_{H_0}}{r^2f},& \mathcal Q^{tr}&=\frac{E_{H_1}}{2r^2},& \mathcal Q^{rr}&=\frac{fE_{H_2}}{r^2},\\
\mathcal Q^\flat&=\frac{E_K}{r^2},& \mathcal Q_{\rm trace}&=-f\mathcal Q^{tt}+\mathcal Q^{rr}/f.
\end{aligned}
\end{equation}
\begin{align}
\mathcal Q^t&=\frac{2r^2}{j}\left[\dot{\mathcal Q}^{tt}+(\mathcal Q^{tr})'+(f'/f+2/r)\mathcal Q^{tr}\right],\\
\mathcal Q^r&=\frac{2r^2}{j}\left[\dot{\mathcal Q}^{tr}+(\mathcal Q^{rr})'+ff'\mathcal Q^{tt}/2+(2/r-f'/2f)\mathcal Q^{rr}-(f/r)\mathcal Q^\flat\right],\\
\mathcal Q^\sharp&=\frac{2r^2}{L}\left[\dot{\mathcal Q}^t+(\mathcal Q^r)'+2\mathcal Q^r/r+\mathcal Q^\flat\right].
\end{align}
The angular components above follow from the source conservation relations of Ref.~\cite{baseline}, Eq.~(IV.12). With $\Lambda=L+6/r=2d/r$, the two master source projections are
\begin{align}\mathscr S_-[h_e]&=\frac{2r}{L}\left[\partial_t\mathcal P^r+D(f\mathcal P^t)\right],\label{eq:source_axial}\\
\mathscr S_+[h_o]&=f\left\{\frac{4\mathcal Q^r}{\Lambda}-\frac{\mathcal Q^\sharp}{r}+\frac{2}{j\Lambda}\left[\begin{aligned}
 &-2r^2D\mathcal Q_{\rm trace}+\frac{24\mathcal Q^{rr}}{\Lambda}+2rf\mathcal Q^\flat\\
 &+\frac r\Lambda\left(L(L-2)+\frac{12(L-3)}r+\frac{84}{r^2}\right)\mathcal Q_{\rm trace}
 \end{aligned}\right]\right\}.\label{eq:source}
\end{align}
These source projections enter the GR master equations of Ref.~\cite{mp}, with the normalization of Eqs.~(IV.9) and (IV.14) of Ref.~\cite{baseline}. Since the curvature sources enter at first EFT order, the metric perturbations in them are reconstructed from the zeroth-order fields using Eqs.~(IV.10), (IV.15) and (IV.39) of Ref.~\cite{baseline}:
\begin{alignat}{2}
h_t&=\tfrac12 D(r\Psi_-),& \qquad h_r&=\frac{r}{2f}\partial_t\Psi_-,\label{eq:reconstruction_axial}\\
K&=D\Psi_++\frac{n(n+1)r^2+3nr+6}{r^2d}\Psi_+,\\
H_0=H_2&=\frac r{2f}(D^2+\partial_t^2+2z_+D)\Psi_+,&
\qquad H_1&=\frac r f(D+z_+)\dot\Psi_+ .\label{eq:reconstruction}
\end{alignat}
The vacuum relations thus enter only after the off-shell variation. Reconstruction of the first-order metric is discussed in Sec.~\ref{sec:metric_equivalence}.

\subsection{Order reduction and coupled equations}
After inserting the vacuum reconstruction \eqref{eq:reconstruction_axial}--\eqref{eq:reconstruction} into the source projections \eqref{eq:source_axial} and \eqref{eq:source}, higher derivatives are eliminated using the zeroth-order equations \cite{parker,baseline}. Using $D^2\Psi_i=(V_{i,0}+s^2)\Psi_i$ on a GR Fourier mode, successive derivatives are reduced using
\begin{equation}
D(\mathsf a\Psi_i+\mathsf bD\Psi_i)=[f\mathsf a'+\mathsf b(V_{i,0}+s^2)]\Psi_i+(\mathsf a+f\mathsf b')D\Psi_i.\label{eq:reduce}
\end{equation}
Here $\mathsf a,\mathsf b$ are arbitrary radial coefficients, and $\partial_r=D/f$, $\partial_t=s=-i\omega$ on the reconstructed mode in either parity sector. 
The coefficient of $\gamma''$ in the axial equation illustrates the reduction. Set $\eta'=0$. Varying $-c_o(H_0+H_2)B_o$ in the action with respect to $h_t$ produces $j^{-1}[c_o(H_0+H_2)]'$ in $\mathcal P^t$, whereas $\partial_t\mathcal P^r$ contains no second radial derivative of $\gamma$ by Eq.~\eqref{eq:odd_radial_source}. The only $\gamma''$ contribution to Eq.~\eqref{eq:source_axial} is therefore
\begin{equation}
 \left.\mathscr S_-[h_e]\right|_{\gamma''}=\frac{f^2}{4r}\gamma''(H_0+H_2).
\end{equation}
Substitution of the compact reconstruction \eqref{eq:reconstruction} and use of the reduction rule \eqref{eq:reduce} give
\begin{equation}
 \left.\mathcal C_{-+}\right|_{\gamma''}=\frac{f\gamma''}{4}\big(V_{+,0}+2s^2+2z_+D\big).
\end{equation}
Applying the same reconstruction and reduction to the remaining source terms gives $\mathscr S_-[h_e^{(0)}]=\calC_{-+}\Psi_+$ and $\mathscr S_+[h_o^{(0)}]=\calC_{+-}\Psi_-$ on the GR solutions, where $\calC_{ik}=A_{ik}+B_{ik}D$ ($i\ne k$). The explicit coefficients are given in Appendix~\ref{app:cross}.

To combine the odd coupling with the diagonal potentials, we use the canonical master fields of Ref.~\cite{baseline} (Appendix~\ref{app:fieldmaps}). The diagonal field redefinitions start at $O(\eps)$ and hence leave the first-order cross operators unchanged. The resulting coupled master equations are
\begin{equation}\boxed{\begin{pmatrix}D_{\mathcal G}^2+\omega^2-\widehat V_-&0\\0&D_{\mathcal G}^2+\omega^2-\widehat V_+\end{pmatrix}\binom{\Psi_-}{\Psi_+}=\eps\begin{pmatrix}0&A_{-+}+B_{-+}D\\A_{+-}+B_{+-}D&0\end{pmatrix}\binom{\Psi_-}{\Psi_+}.}\label{eq:master}\end{equation}
The use of $D$ instead of $D_{\mathcal G}$ in the cross terms is equivalent through first order. For a purely parity-odd interaction $b_1=\delta_1=\varphi=\mu=\tau=0$, and the diagonal operators retain their GR form. The converse limit $\eta=\gamma=0$ recovers the decoupled equations of Ref.~\cite{baseline}. The coefficients in Appendix~\ref{app:cross} are real for real $s^2$, and the derivative coupling $B_{ik}$ is frequency independent. Order reduction retains the two gravitational degrees of freedom of GR.
The dependence on the curvature action is confined to the background solution and the five radial profiles. Given $F$, its derivatives on $(6u^2,-6u^3,0,0)$ determine the profiles, from which the diagonal potentials and cross coefficients follow.

\section{Boundary conditions and equivalence to metric perturbations}\label{sec:equiv}
\subsection{Boundary conditions}
The asymptotic behavior of the coupling operators follows from Appendix~\ref{app:cross}: $A_{ik},B_{ik}=O(f)$ as $r\to2$; for an interaction of degree $N\ge3$ they have $A_{ik}=O(r^{4-3N})$ and $B_{ik}=O(r^{3-3N})$ at infinity. 
In the presence of an even correction the horizon is at $B(r_h)=0$, hence $r_h=2-\eps b_1(2)/f'(2)+O(\eps^2)$, and $A$ has the same simple zero for a regular nonextremal solution. If $A=A'_h(r-r_h)+\cdots$ and $B=B'_h(r-r_h)+\cdots$, then $x=(2\kappa_h)^{-1}\log(r-r_h)+O(1)$, with $\kappa_h=\sqrt{A'_hB'_h}/2$. A horizon-fixed radial coordinate, or the unexpanded corrected zero and tortoise, is required for imposing the ingoing condition, since the fixed-$r$ expansion of $1/\mathcal G$ is nonuniform at the horizon. In the already first-order cross terms the factor $r-2$ can be replaced by $r-r_h$ after the corresponding smooth change of coordinate; the difference contributes only at second order. 

Equation~\eqref{eq:kregular} makes $k_\pm$ manifestly smooth at the GR horizon even though $w_\pm$ can have a simple pole. Since $D=f\partial_r$ and $V_{\pm,0}=O(f)$, all the explicit curvature terms in $\widehat V_\pm$ vanish there and, to first order, at the physical horizon in a horizon-fixed chart. The geometric pieces vanish at the common simple zero of $A$ and $B$, where $(AB)'=0$. The new mixed terms are likewise regular by the extracted factor in Appendix~\ref{app:cross}.

Write the off-diagonal matrices as $\mathbf A,\mathbf B$ and the diagonal potential matrix as $\widehat{\mathbf V}=\operatorname{diag}(\widehat V_-,\widehat V_+)$. Introduce the horizon-fixed radial coordinate $\varrho=2r/r_h$ and $\mathcal G_H=(2/r_h)\mathcal G$, so $D_{\mathcal G}=\mathcal G_H\partial_\varrho$. All radial coefficients in the following equation are evaluated at $r=r_h\varrho/2$. Factoring out the ingoing phase, $\boldsymbol\Psi=e^{-i\omega x}\mathbf p(\varrho)$, in Eq.~\eqref{eq:master} gives, through first EFT order,
\begin{align}
 \mathcal G_H\partial_\varrho^2\mathbf p
 +\big[(\partial_\varrho\mathcal G_H-2i\omega)\mathbf I-\eps\mathbf B\big]\partial_\varrho\mathbf p
 -\frac{\widehat{\mathbf V}+\eps(\mathbf A-i\omega\mathbf B)}{\mathcal G_H}\mathbf p=0.
 \label{eq:matrixhorizon}
\end{align}
The last matrix coefficient is smooth at $\varrho=2$, since the potentials and the first-order cross terms vanish with $\mathcal G_H$. Substituting a leading power $(\varrho-2)^\nu$ gives the scalar indicial factor $\nu[\nu\partial_\varrho\mathcal G_H(2)-2i\omega]$ multiplying the identity. The indices $0$ and $2i\omega/\partial_\varrho\mathcal G_H(2)$ each have multiplicity two. Away from resonances (in particular when their difference is not an integer), the regular index-zero series has two freely specifiable amplitudes. The mixed terms thus preserve the two-dimensional ingoing subspace. Their falloff at infinity leaves the outgoing exponent unchanged. The QNM conditions in the corrected tortoise coordinate are $\boldsymbol\Psi\sim e^{-i\omega x}\mathbf a_H$ at the future horizon and $\boldsymbol\Psi\sim e^{i\omega x}\mathbf a_\infty$ at infinity, with constant two-component amplitudes.

\subsection{Master-field transformations and reciprocity}
The first-derivative coupling can be removed by $\boldsymbol\Psi=(\mathbf I+\eps\mathbf S)\boldsymbol\Phi$ with
\begin{equation} D\mathbf S=\tfrac12\mathbf B,\qquad \mathbf S(r)=-\frac12\int_r^\infty \frac{\mathbf B(\tilde r)}{f(\tilde r)}\dd\tilde r.\end{equation}
The corresponding matrix potential correction is
\begin{equation}\Delta\mathbf V_{\rm cross}=\mathbf A-\tfrac12 D\mathbf B+[\mathbf V_0,\mathbf S],\qquad \mathbf V_0=\operatorname{diag}(V_{-,0},V_{+,0}).\end{equation}
Indeed $\mathbf B/f$ is bounded at the GR horizon and integrable at infinity, so $\mathbf S$ approaches a finite constant $\mathbf S_H$ there and vanishes at infinity. The transformation maps the ingoing amplitudes by $\mathbf a_H\mapsto(\mathbf I+\eps\mathbf S_H)\mathbf a_H$ and leaves the outgoing amplitudes at infinity unchanged. The matrix is perturbatively invertible at both ends and throughout the exterior. This background-dependent transformation of the master variables preserves the QNM boundary subspaces and yields a generally frequency-dependent matrix potential.

A second transformation makes the reciprocity of the two coupling operators explicit. At fixed frequency, the formal transpose with respect to $\dd r_*$ (without complex conjugation) satisfies the following identity on axial GR solutions:
\begin{equation}(\calC_{+-}-\calC_{-+}^{T})\psi_-=\calL_+[(\mathfrak t+\mathfrak qD)\psi_-],\qquad \calL_-\psi_-=0,\label{eq:reciprocity}\end{equation}
where $\calC_{-+}^T=A_{-+}-(DB_{-+})-B_{-+}D$. The explicit coefficients $\mathfrak t,\mathfrak q$ and the proof are given in Appendix~\ref{app:reciprocity}.
Taking $\Psi_+=\Phi_++\eps(\mathfrak t+\mathfrak qD)\Phi_-$, $\Psi_-=\Phi_-$ gives transpose off-diagonal operators on the GR branch; the map is regular and decays at infinity for the polynomial EFT responses. At the horizon $D\Phi_-\sim-i\omega\Phi_-$, so it changes only the finite ingoing amplitude, without producing an outgoing component; the inverse exists order by order. Its contribution to a QNM matrix element vanishes by the GR equation with the same QNM boundary conditions.

\subsection{Metric reconstruction}\label{sec:metric_equivalence}
The metric reconstruction follows by inverting the perturbative master-field transformations, including the diagonal map in Appendix~\ref{app:fieldmaps}, and expanding the geometric master definitions in a horizon-fixed chart with ingoing time $t+x$. The background and field-definition corrections act on the regular zeroth-order metric. Subtracting these corrections gives the sourced GR master fields for the first-order metric. The sources comprise the even terms of Ref.~\cite{baseline} and the odd terms of Sec.~\ref{sec:source}. The latter are conserved by Eq.~\eqref{eq:oddward} and smooth in ingoing coordinates because they are local curvature variations of the regular background and zeroth-order perturbation.

The reconstruction for a conserved GR source and $\ell\geq2$ in Appendix~C.1 of Ref.~\cite{baseline} then applies to each parity. Its covariant odd reconstruction [Eq.~(C.1)] is regular at the horizon. The even reconstruction [Eqs.~(C.2)--(C.7)] includes the sourced trace equation and requires nonvanishing $(n+1)/r\pm i\omega_0$ on the respective ingoing and outgoing domains, where $\omega_0$ is the GR frequency. This condition holds on the real exterior for $\operatorname{Re}\omega_0\ne0$ and must also hold on any complex contour used in reconstruction. The reconstruction and the geometric master definitions preserve ingoing regularity in both directions. In varying a QNM family, the frequency-dependent boundary phase must be retained before taking the first-order variation.

At infinity the nontrivial polynomial curvature corrections and the regular field transformations decay; quadratic curvature terms have no vacuum bulk dynamics at this order. The odd sources involve local derivatives of outgoing zeroth-order modes, suppressed by background curvature. The sourced reconstruction and geometric master definitions preserve the outgoing asymptotic expansion selected by analytic continuation of the Jost solution. The master and metric QNM problems are therefore equivalent at first EFT order for nonzero isolated modes satisfying the nonresonance and reconstruction conditions above.

\section{Quasinormal modes}\label{sec:qnm}
\subsection{Frequency shifts of a degenerate doublet}
Let $\omega_0$ be a common isolated GR QNM frequency, simple in each parity sector and satisfying the conditions of Sec.~\ref{sec:metric_equivalence}. For a fixed multipole and overtone, write Eq.~\eqref{eq:master} with all terms on the left as $\mathbb L(\omega,\eps)\boldsymbol\Psi=0$, with $\mathbb L=\mathbb L_0+\eps\mathbb L_1+O(\eps^2)$. The background and diagonal-potential changes are included in $\mathbb L_1$; the off-diagonal entries are $-\mathcal C_{ik}$. Let $\psi_i$ and $\widetilde\psi_i$ denote the right and left GR modes of the corresponding radial boundary problem. For the expansion $\omega=\omega_0+\eps\delta\omega$, $\boldsymbol\Psi^{(0)}=(\mathfrak c_-\psi_-,\mathfrak c_+\psi_+)^T$, the first-order equation reads
\begin{equation}
 \mathbb L_0(\omega_0)\boldsymbol\Psi^{(1)}=-[\mathbb L_1(\omega_0)+\delta\omega\,\partial_\omega\mathbb L_0(\omega_0)]\boldsymbol\Psi^{(0)}.
\end{equation}
Projection onto the two left modes gives the solvability conditions \cite{mcmanus,cano22} in a QNM-compatible pairing, defined by analytic continuation of the radial bilinear form or by left and right null vectors after factoring out the physical boundary phases. For simple roots the frequency denominators are nonzero, and the conditions take the form $\sum_k\mathsf M_{ik}\mathfrak c_k=\delta\omega\mathfrak c_i$, with
\begin{equation}\label{eq:projection}
 \mathsf M_{ik}=-\frac{\langle\widetilde\psi_i,\mathbb L_{1,ik}(\omega_0)\psi_k\rangle}{\langle\widetilde\psi_i,\partial_\omega\mathcal L_i(\omega_0)\psi_i\rangle}.
\end{equation}
When the boundary conditions depend explicitly on the parameters, the derivative is taken of the entire boundary-value operator in a fixed-domain representation, including the boundary phase and endpoint rows. The radial pairing is regularized because the real-axis QNM norm diverges. For a diagonalizable projected matrix, the two first-order frequency shifts are
\begin{equation}\mathsf M=\begin{pmatrix}d_-&c_{-+}\\c_{+-}&d_+\end{pmatrix},\qquad\delta\omega_{1,2}=\frac{d_-+d_+}{2}\pm\sqrt{\frac{(d_--d_+)^2}{4}+c_{-+}c_{+-}}.\end{equation}
For pure odd couplings $d_-=d_+=0$: the two frequency shifts are opposite, and changing the overall sign of the parity-odd coupling interchanges the branches. The unordered doublet alone is insensitive to that sign. The product of the cross matrix elements is invariant under the relative constant normalization of the two master fields. 

The relation between the axial and polar GR modes simplifies this two-dimensional spectral problem. We use the Darboux transformation \cite{chandra,darboux}, with
\begin{equation}\kappa_{\rm D}=n(n+1)/3,\quad W=\kappa_{\rm D}+\frac{3f}{rd},\quad V_{\pm,0}=W^2\pm DW-\kappa_{\rm D}^2,\quad S_0^2=\kappa_{\rm D}^2+\omega^2.\end{equation}
Let $T=D+W$ and $T^T=-D+W$. Then $T^TT=-D^2+V_{-,0}+\kappa_{\rm D}^2$ and $TT^T=-D^2+V_{+,0}+\kappa_{\rm D}^2$. These factorizations imply $\mathcal L_+T=T\mathcal L_-$, and on an odd GR solution $T^TT\psi_-=S_0^2\psi_-$. Away from algebraically special values ($S_0\ne0$), take $\psi_+=T\psi_-/S_0$. The Darboux map multiplies the horizon and infinity amplitudes by $(\kappa_{\rm D}-i\omega)/S_0$ and $(\kappa_{\rm D}+i\omega)/S_0$, respectively, preserving their ingoing and outgoing character. With the same regularized bilinear pairing in both sectors, integration by parts (without complex conjugation) gives
\begin{equation}
 \langle\psi_+,\psi_+\rangle=\frac{\langle\psi_-,T^TT\psi_-\rangle}{S_0^2}=\langle\psi_-,\psi_-\rangle.
\end{equation}
This identity is defined by analytic continuation from contours on which the boundary terms vanish, or equivalently by retaining the QNM boundary contributions. Because $\partial_\omega\mathcal L_i=2\omega$ in the untransformed radial equations, their two generalized frequency norms coincide in this normalization. The reciprocity identity \eqref{eq:reciprocity} then gives equal cross matrix elements: the extra $\mathcal L_+$ term projects to zero. Hence $c_{-+}=c_{+-}$ in the normalized Darboux basis.
In this basis the cross matrix element reduces to a scalar perturbation of the axial equation: substituting $(D+W)\psi_-/S_0$ for $\psi_+$ eliminates the polar mode, and $D^2\psi_-$ is reduced with the GR equation. In the regularized bilinear pairing, a term $\psi_-G D\psi_-$ integrates to $-(DG)\psi_-^2/2$. The resulting scalar insertion is
\begin{equation}
 K_-=\frac{A_{-+}W+B_{-+}(V_{-,0}-\omega^2+DW)-\tfrac12D(A_{-+}+B_{-+}W)}{S_0}.\label{eq:scalarinsertion}
\end{equation}

\subsection{Spectral calculation}\label{sec:numerics}
All examples below have the Schwarzschild background. Since the perturbing operators vanish at the horizon and at infinity in the original radial equation, we factor out the GR ingoing and outgoing phases. In the compact coordinate $y=2/r$, write $\Psi_-=e^{i\omega r_*}f^{-4i\omega}\chi(y)$. The compact GR equation is
\begin{equation}
0={}\frac{y^2(1-y)}4 \partial_y^2\chi+
\left[\frac y2-\frac{3y^2}4-i\omega(1-2y^2)\right]\partial_y\chi +\left[2i\omega y+4\omega^2(1+y)-\frac j4+\frac{3y}4\right]\chi .
\end{equation}
At $y=1$ the ingoing branch has a regular Frobenius series for $\chi$. At $y=0$ the physical outgoing branch is selected by continuation from a domain of convergence or along a complex radial ray. Smoothness on the real compact interval alone does not distinguish the two branches for a damped mode. Matching the ingoing and outgoing solutions along a complex radial ray provides an independent check of the benchmark GR roots.

The scalar insertion $K_-$ in Eq.~\eqref{eq:scalarinsertion} contributes $-K_-/(y^2f)$ to the multiplication operator; for $P^2$ the axial insertion is its potential correction. All insertions used here have finite compact endpoint limits (zero at infinity). On Chebyshev--Lobatto nodes $y_a=[1+\cos(\pi a/N_r)]/2$, $a=0,\ldots,N_r$, with $N_r=45,65$, the derivative matrices and radial coefficients define the discretized operator, with the limiting equations in the endpoint rows. The fundamental root is selected near the corresponding GR frequency.

For each GR root, the left and right null vectors $\mathbf l^\dagger,\mathbf v$ of the boundary-reduced matrix $\mathsf Q$ give $\partial_\eps\omega=-\mathbf l^\dagger\mathsf Q_\eps\mathbf v/(\mathbf l^\dagger\mathsf Q_\omega\mathbf v)$, with derivatives of the full compact operator, including endpoint rows [Eq.~\eqref{eq:projection}]. The dagger labels the algebraic left row, without a Hermitian QNM inner product. The same projection yields the diagonal axial shift in the mixed quartic example; the polar shift vanishes.

\subsection{Cubic and quartic benchmarks}
The curvature responses of the pure parity-odd examples are listed in Table~\ref{tab:profiles} for unit dimensionless couplings.

\begin{table}[!htbp]
\centering
\caption{Parity-odd responses for representative curvature interactions (unit coupling).}\label{tab:profiles}
\setlength{\tabcolsep}{8pt}
\renewcommand{\arraystretch}{1.22}
\begin{tabular*}{0.68\linewidth}{@{\extracolsep{\fill}}lcc@{}}
\toprule
Interaction & $\eta$ & $\gamma$ \\
\midrule
$P$       & $1$           & $0$          \\
$Q$       & $-3/(2r^3)$   & $9/(2r^3)$   \\
$XP$      & $6/r^6$       & $0$          \\
$3YP-2XQ$ & $0$           & $-54/r^9$    \\
\bottomrule
\end{tabular*}
\end{table}

For comparison with the cubic and quartic results in Refs.~\cite{cano22,cano23}, the normalization of the curvature invariants is important. From Eq.~\eqref{eq:curvnorm}, the cubic dual contraction is $-16Q$, and the product $(C_{abcd}C^{abcd})(C_{efgh}{}^*C^{efgh})$ is $64XP$. These are the Weyl representatives of the corresponding Riemann interactions on the vacuum branch. The dimensionful cubic and quartic coefficients are divided by $M^4$ and $M^6$, respectively. Reversing the overall sign of a pure odd interaction interchanges the two shifts. Table~\ref{tab:bench} therefore compares the shift with positive real part for $16Q$ and $64XP$ with the static limit of the literature results.

\begin{table}[!htbp]
\centering
\caption{First-order shifts $\delta\omega$ of the fundamental doublet with $\operatorname{Re}\delta\omega>0$, in mass units. Literature values are the zero-spin fit coefficients of Ref.~\cite{cano23} (Tables I--IV).}\label{tab:bench}
\setlength{\tabcolsep}{7pt}
\renewcommand{\arraystretch}{1.22}
\begin{tabular*}{0.94\linewidth}{@{\extracolsep{\fill}}lccc@{}}
\toprule
Interaction & $\ell$ & This work: $\delta\omega$ & Teukolsky static fit \\
\midrule
$16Q$  & 2 & $0.197067-0.150850i$ & $0.197-0.151i$ \\
$16Q$  & 3 & $0.304273-0.142487i$ & $0.304-0.142i$ \\
\addlinespace[2pt]
$64XP$ & 2 & $0.073712+0.136392i$ & $0.074+0.136i$ \\
$64XP$ & 3 & $0.320960+0.315517i$ & $0.321+0.316i$ \\
\bottomrule
\end{tabular*}
\end{table}

The GR reference frequencies are $0.373672-0.088962i$ and $0.599443-0.092703i$ for $\ell=2,3$, respectively. The frequency shifts in the cubic, quartic and quintic examples agree to six decimal places on the two grids. The cubic and quartic results differ from the published zero-spin Teukolsky fits by less than $0.4\%$ in relative complex modulus; the reference values have fitting and rounding uncertainties.
\FloatBarrier
\Needspace{7\baselineskip}
\subsection{Quintic curvature interaction}
The quintic interaction $F_5=3YP-2XQ$ isolates the coupling in the degenerate Weyl eigenplane. Its odd responses are $\eta=0$ and $\gamma=-54u^3$ (Table~\ref{tab:profiles}). Since $F_0=\mu=\tau=0$, the background and both diagonal potentials are unchanged. For a unit coefficient of $F_5$, the first-order frequency shifts of the fundamental modes are $0.004525+0.000640i$ and $0.003432+0.001171i$ for $\ell=2$ and $\ell=3$, respectively, with the partner shifts given by their negatives.
The nonzero splitting is due entirely to the trace-free Weyl response, so a radial Pontryagin coefficient alone does not describe general parity-odd curvature interactions.

\subsection{Mixed quartic interactions}
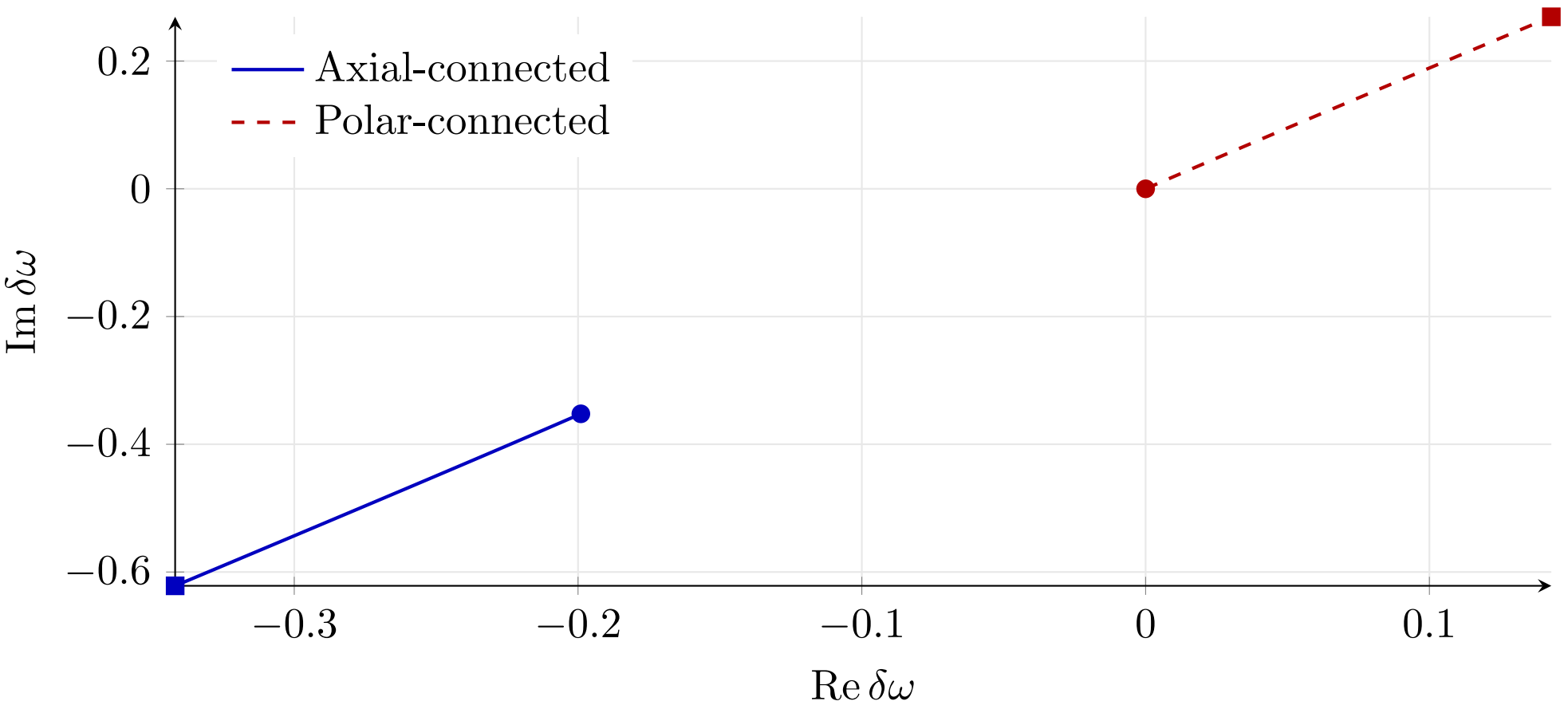
\begin{figure}[htbp]
\centering
\begin{tikzpicture}
\begin{axis}[width=.79\linewidth,height=6.3cm,scaled ticks=false,xtick={-0.3,-0.2,-0.1,0,0.1},ytick={-0.6,-0.4,-0.2,0,0.2},tick label style={/pgf/number format/fixed,/pgf/number format/precision=1},xlabel={$\operatorname{Re}\delta\omega$},ylabel={$\operatorname{Im}\delta\omega$},grid=major,grid style={gray!18},legend pos=north west,legend style={draw=none,font=\small},axis lines=left]
\addplot[blue!75!black,thick,no marks] coordinates {(-0.19900698,-0.35232000) (-0.19907511,-0.35245190) (-0.19927921,-0.35284698) (-0.19961848,-0.35350351) (-0.20009154,-0.35441859) (-0.20069653,-0.35558828) (-0.20143111,-0.35700764) (-0.20229253,-0.35867086) (-0.20327763,-0.36057134) (-0.20438297,-0.36270186) (-0.20560478,-0.36505463) (-0.20693913,-0.36762147) (-0.20838187,-0.37039390) (-0.20992880,-0.37336326) (-0.21157559,-0.37652081) (-0.21331793,-0.37985779) (-0.21515152,-0.38336555) (-0.21707209,-0.38703557) (-0.21907546,-0.39085953) (-0.22115755,-0.39482936) (-0.22331438,-0.39893727) (-0.22554213,-0.40317576) (-0.22783711,-0.40753766) (-0.23019578,-0.41201612) (-0.23261475,-0.41660463) (-0.23509080,-0.42129701) (-0.23762086,-0.42608741) (-0.24020202,-0.43097031) (-0.24283151,-0.43594048) (-0.24550672,-0.44099302) (-0.24822519,-0.44612330) (-0.25098458,-0.45132696) (-0.25378270,-0.45659993) (-0.25661748,-0.46193837) (-0.25948697,-0.46733868) (-0.26238934,-0.47279747) (-0.26532285,-0.47831158) (-0.26828588,-0.48387803) (-0.27127690,-0.48949403) (-0.27429448,-0.49515697) (-0.27733726,-0.50086439) (-0.28040397,-0.50661398) (-0.28349342,-0.51240357) (-0.28660446,-0.51823115) (-0.28973606,-0.52409479) (-0.29288719,-0.52999271) (-0.29605694,-0.53592322) (-0.29924440,-0.54188474) (-0.30244874,-0.54787576) (-0.30566918,-0.55389489) (-0.30890498,-0.55994080) (-0.31215542,-0.56601226) (-0.31541985,-0.57210807) (-0.31869765,-0.57822714) (-0.32198821,-0.58436842) (-0.32529100,-0.59053092) (-0.32860546,-0.59671370) (-0.33193111,-0.60291590) (-0.33526747,-0.60913666) (-0.33861410,-0.61537521) (-0.34197056,-0.62163079)};\addlegendentry{Axial-connected}
\addplot[blue!75!black,only marks,mark=*,forget plot] coordinates {(-0.19900698,-0.35232000)};
\addplot[blue!75!black,only marks,mark=square*,forget plot] coordinates {(-0.34197056,-0.62163079)};
\addplot[red!70!black,thick,dashed,no marks] coordinates {(0.00000000,0.00000000) (0.00006813,0.00013189) (0.00027224,0.00052698) (0.00061150,0.00118351) (0.00108456,0.00209859) (0.00168955,0.00326827) (0.00242413,0.00468763) (0.00328555,0.00635085) (0.00427066,0.00825134) (0.00537599,0.01038185) (0.00659781,0.01273462) (0.00793215,0.01530146) (0.00937490,0.01807389) (0.01092182,0.02104326) (0.01256861,0.02420080) (0.01431096,0.02753779) (0.01614454,0.03104555) (0.01806511,0.03471556) (0.02006848,0.03853953) (0.02215057,0.04250936) (0.02430741,0.04661726) (0.02653516,0.05085575) (0.02883014,0.05521765) (0.03118881,0.05969611) (0.03360778,0.06428462) (0.03608383,0.06897700) (0.03861389,0.07376741) (0.04119504,0.07865031) (0.04382453,0.08362048) (0.04649974,0.08867302) (0.04921821,0.09380329) (0.05197760,0.09900696) (0.05477573,0.10427993) (0.05761051,0.10961837) (0.06048000,0.11501867) (0.06338236,0.12047747) (0.06631587,0.12599158) (0.06927890,0.13155803) (0.07226993,0.13717403) (0.07528750,0.14283697) (0.07833029,0.14854438) (0.08139700,0.15429397) (0.08448644,0.16008357) (0.08759749,0.16591115) (0.09072908,0.17177479) (0.09388022,0.17767271) (0.09704996,0.18360322) (0.10023742,0.18956473) (0.10344177,0.19555576) (0.10666221,0.20157489) (0.10989800,0.20762080) (0.11314844,0.21369225) (0.11641288,0.21978807) (0.11969067,0.22590714) (0.12298124,0.23204842) (0.12628402,0.23821091) (0.12959848,0.24439370) (0.13292413,0.25059589) (0.13626050,0.25681666) (0.13960712,0.26305520) (0.14296358,0.26931078)};\addlegendentry{Polar-connected}
\addplot[red!70!black,only marks,mark=*,forget plot] coordinates {(0.00000000,0.00000000)};
\addplot[red!70!black,only marks,mark=square*,forget plot] coordinates {(0.14296358,0.26931078)};
\end{axis}
\end{tikzpicture}
\caption{First-order QNM frequency shifts of the quadrupolar fundamental for $F=64(P^2+\beta XP)$ as $\beta$ varies from $0$ (circles) to $3$ (squares). The physical frequencies are $M\omega_{\rm phys}=\omega_0+\eps\,\delta\omega+O(\eps^2)$.}\label{fig:mixed}
\end{figure}

Parity-preserving interactions can themselves split the GR doublet. The competition between the diagonal splitting and the odd coupling was discussed in Ref.~\cite{cano22}. To illustrate this within the general response formalism, consider the quartic interaction $F=64(P^2+\beta XP)$, with a small common EFT coefficient $\eps$ and a real relative coupling $\beta$. Here $F_0=\tau=0$, $\mu=9216u^2$, $\eta=384\beta u^2$ and $\gamma=0$. The background remains Schwarzschild. In the even sector the only correction is the axial potential $-1152fjL/r^{10}$; the polar diagonal correction vanishes. The cross matrix elements are proportional to $\beta$. In a reciprocal Darboux basis, for the quadrupolar fundamental the projected matrix therefore takes the form
\begin{equation}
\mathsf M(\beta)=\begin{pmatrix}d_{\rm m}&\beta c_{\rm m}\\\beta c_{\rm m}&0\end{pmatrix},\qquad
\begin{aligned}
d_{\rm m}&=-0.199007-0.352320i,\\
c_{\rm m}&=0.073712+0.136392i.
\end{aligned}
\end{equation}
The two complex frequency shifts are
\begin{equation}
\delta\omega_{1,2}=\frac{d_{\rm m}}2\pm\sqrt{\frac{d_{\rm m}^2}{4}+\beta^2c_{\rm m}^2}.
\end{equation}
For $\beta=0$ the branches are axial and polar. For small $|\beta|$ the shifts away from these two values are quadratic in $\beta$, while the admixture of the other parity is linear in $\beta$ (provided $d_{\rm m}\ne0$). Both scalings refer to the first-order frequency-response matrix, with $\beta$ the relative coupling. Figure~\ref{fig:mixed} shows the trajectories of the two shifts as the relative coupling is varied. Reversing $\beta$ changes the relative sign of the axial and polar components without changing the unordered frequency pair. 

\FloatBarrier
\section{Conclusions}\label{sec:conclusions}
The coupled master equations derived here extend the three-response formulation of Ref.~\cite{baseline} to arbitrary parity-odd curvature polynomials. The dependence of the perturbation equations on the curvature action is contained in five radial functions. In particular, the two odd responses enter the same explicit coupling operators at every curvature degree. Together with the diagonal potentials, these operators specify the linear gravitational dynamics for a given curvature action.

The spherical geometry is insensitive to the odd interactions at first EFT order, but its gravitational perturbations are not. The distinction is especially clear for the quintic interaction $3YP-2XQ$: both diagonal potentials are unchanged and the effective Pontryagin coefficient vanishes, yet the second Weyl response couples axial and polar perturbations and splits the GR QNM doublet. For cubic and quartic interactions, the resulting QNM shifts agree with published values.

Our construction applies to the asymptotically flat branch connected to GR, at first order in the couplings of four-dimensional vacuum curvature EFTs without covariant derivatives of curvature. Under the boundary and reconstruction conditions of Sec.~\ref{sec:equiv}, the master equations describe the same QNM problem as the metric equations. They provide a common starting point for the study of linear gravitational perturbations in this class of theories.

\section*{Acknowledgments}
J. P. is supported by the National Natural Science Foundation of China under Grant No.~12405049.
X.-H. F. is supported by the National Natural Science Foundation of China under Grants No.~11905157 and No.~11935009 and by the Tianjin University Self-Innovation Fund Extreme Basic Research Project under Grant No.~2025XJ21-0007.

\appendix
\section{Details of curvature variations}\label{app:action}
With the perturbation convention of Sec.~\ref{sec:background}, write $h^{(i)}_{\mu\nu}$ for the components of $h_i$ ($i=e,o$). The first connection variations are
\begin{equation}
 (\mathcal A_i)^\mu{}_{\nu\rho}=\tfrac12\bar g^{\mu\lambda}
 (\bar\nabla_\nu h^{(i)}_{\rho\lambda}+\bar\nabla_\rho h^{(i)}_{\nu\lambda}-\bar\nabla_\lambda h^{(i)}_{\nu\rho}),\qquad i=e,o.
\end{equation}
Treat $\mathcal A_i$ as matrix-valued one-forms, with $\rho$ the form index. The mixed connection variation is
\begin{equation}
 \mathcal A_{eo}=-\bar g^{-1}h_e\mathcal A_o-\bar g^{-1}h_o\mathcal A_e.
\end{equation}
With $D_0$ as in Sec.~\ref{sec:background}, the mixed curvature two-form is
\begin{equation}
 [\mathcal R]_{eo}=D_0\mathcal A_{eo}+\mathcal A_e\wedge\mathcal A_o+\mathcal A_o\wedge\mathcal A_e.
\end{equation}
The Weyl variation follows by taking the trace-free part of the varied Riemann tensor, including the variations of metric contractions. For example $\delta_i R_{abcd}=h^{(i)}_{ae}\bar R^e{}_{bcd}+\bar g_{ae}(D_0\mathcal A_i)^e{}_{bcd}$ and, on the Ricci-flat background,
\begin{equation}
 \delta_i C_{abcd}=\delta_i R_{abcd}-\big(\bar g_{a[c}\delta_i R_{d]b}-\bar g_{b[c}\delta_i R_{d]a}\big)+\tfrac13\delta_i R\,\bar g_{a[c}\bar g_{d]b}.
 \label{eq:deltaC}
\end{equation}
The Ricci subtraction is retained because the perturbations are off shell.

\subsection{Pontryagin and Weyl-invariant variations}
For connection-form components $\mathcal A_{i,a}$ (matrices in their two remaining indices), set $\mathcal F_{i,ab}=\bar\nabla_a\mathcal A_{i,b}-\bar\nabla_b\mathcal A_{i,a}$, equivalently the components of $D_0\mathcal A_i$. Then
\begin{align}
 \mathcal J_{eo,t\zeta\phi}&=\operatorname{tr}\big[2(\mathcal A_{eo,t}\bar{\mathcal R}_{\zeta\phi}+\mathcal A_{eo,\zeta}\bar{\mathcal R}_{\phi t}+\mathcal A_{eo,\phi}\bar{\mathcal R}_{t\zeta})\nonumber\\*
 &\quad{}+\mathcal A_{e,t}\mathcal F_{o,\zeta\phi}+\mathcal A_{e,\zeta}\mathcal F_{o,\phi t}+\mathcal A_{e,\phi}\mathcal F_{o,t\zeta}+(e\leftrightarrow o)_{\rm last\ three}\big].
\end{align}
The scalar variation is
\begin{equation}
 \delta_e X=\tfrac14\bar C^{abcd}\delta_e C_{abcd}-\tfrac12 h_e{}^{a}{}_{b}\bar C_{acde}\bar C^{bcde},
 \label{eq:deltaX}
\end{equation}
where all indices on $h_e$ are raised with the background metric. The odd density can equivalently be computed from $\delta_o(\sqrt{-g}P)\dd^4x=\tfrac12\dd\operatorname{tr}(\mathcal A_o\wedge\bar{\mathcal R})$. Thus no second-order Weyl eigenvector or second variation of the Hodge dual is needed in Eq.~\eqref{eq:weighted}.
The scalar amplitude in Eq.~\eqref{eq:PXlinear} is
\begin{align}
r^4\mathcal X_e&=rf(H_0+K)''-2r\dot H_1'+\frac r f(\ddot H_2-\ddot K)
+\left(\frac5r-1\right)H_0'+\left(\frac3r-1\right)H_2'\nonumber\\*
&\quad{}+\frac{2}{r}K'+(3-f^{-1})\dot H_1+\frac{j}{2r}H_0+\left(\frac{4-j}{2r}-\frac{12}{r^2}\right)H_2+\frac{L}{r}K.\label{eq:Xe}
\end{align}
Here Ricci traces do not contribute to $\bar C^{abcd}\delta_e C_{abcd}$ because the background Weyl tensor is trace free. The contraction with the metric variation in Eq.~\eqref{eq:deltaX} is nevertheless required. The first identity in Eq.~\eqref{eq:PXlinear} follows by retaining the three complementary curvature-form pairs $(tr,\zeta\phi)$, $(t\zeta,\phi r)$ and $(t\phi,r\zeta)$ in the variation of $\operatorname{tr}(\mathcal R\wedge\mathcal R)/4$; the Legendre equation removes the second angular derivative.

\subsection{Angular reduction of the connection term}
The radial identities \eqref{eq:Jradial_start}--\eqref{eq:UJ} follow by using the connection and curvature variations above in Eq.~\eqref{eq:pontryagin_current}, eliminating $\mathcal Y_{\zeta\zeta}$ with Eq.~\eqref{eq:legendre}, and collecting the three harmonic monomials in Eq.~\eqref{eq:Jangular}. They are identities in the independent radial amplitudes and their derivatives, before imposing $H_0=H_2$ or any radial field equation.
The Legendre equation also gives the two pointwise identities
\begin{align}
 (1-\zeta^2)\mathcal Y_\zeta^2-j\mathcal Y^2
 &=\partial_\zeta[(1-\zeta^2)\mathcal Y\mathcal Y_\zeta],\\
 \mathcal Y_\zeta^2-j\zeta\mathcal Y\mathcal Y_\zeta-\tfrac j2\mathcal Y^2
 &=\tfrac12\partial_\zeta[(1-\zeta^2)(\zeta\mathcal Y_\zeta^2+\mathcal Y\mathcal Y_\zeta)].
\end{align}
Combining them with $\mathcal J_1=-j(\mathcal J_2+\mathcal J_3)$, one obtains
\begin{equation}
\tfrac14\mathcal J_{eo,t\zeta\phi}={}[\mathcal J_0+\tfrac j2(\mathcal J_2-\mathcal J_3)]\mathcal Y^2 +\tfrac12\partial_\zeta\big[(1-\zeta^2)((\mathcal J_2+\mathcal J_3)\zeta\mathcal Y_\zeta^2+(\mathcal J_2-\mathcal J_3)\mathcal Y\mathcal Y_\zeta)\big].\label{eq:Jtotal}
\end{equation}
The last term integrates to zero because the normalized Legendre polynomial and its derivative are finite at both poles.

\section{Diagonal potentials and field transformations}\label{app:diag}
\subsection{Coefficients of the polar potential}
The coefficients entering Eq.~\eqref{eq:polar_potential} are those of Eqs.~(E.1)--(E.5) of Ref.~\cite{baseline}:
\begin{align}
C_b&=\frac{3[n^2(n+2)r^3-3n^2r^2-9nr-9]}{r^2d^3},\\
C_U&=\frac{n^2(n+2)r^3-3n^2r^2-15nr-27}{2d^3},\\
C_1&=\frac{8}{r^5d^3}\big[n^3(n^2+n+1)r^5+3n^2(3n^2+n+2)r^4+3n^2(12n-7)r^3\nonumber\\*
&\quad{}+36n(3n-1)r^2+9(17n-3)r+81\big],\\
C_2&=-\frac{4}{r^4d^2}\big[2n^2r^4-15n^2r^3+(24n^2-30n)r^2+(72n-27)r+72\big],\\
C_3&=\frac{4(r-2)(nr^2-4nr-6)}{r^3d},\qquad C_4=-f^2.
\end{align}

\subsection{Geometric and canonical master variables}\label{app:fieldmaps}
We use the geometric master-field convention of Sec.~VI.1 of Ref.~\cite{baseline}, in the radial coordinate and notation used here. Let $\widetilde h_a$, $\widetilde h_{ab}$ and $\widetilde K$ denote the gauge-invariant orbit amplitudes and angular trace in the Martel--Poisson construction \cite{mp}. They coincide with the corresponding metric amplitudes in RW gauge. On the corrected geometry let $r^a=\nabla^a r$, with $\nabla_a$ the orbit covariant derivative, and choose the orbit volume tensor so that the odd master variable reduces to Eq.~\eqref{eq:master_definition} in GR. The geometric fields are
\begin{align}
 Z_-&=\frac{2r}{L}\varepsilon^{ab}\left(\nabla_a\widetilde h_b-\frac{2r_a}{r}\widetilde h_b\right),\nonumber\\*
 Z_+&=\frac{r}{n+1}\left[\widetilde K+\frac{r^ar^b\widetilde h_{ab}-rr^a\nabla_a\widetilde K}{n+3/r}\right].
\end{align}
In the coordinates $(t,r)$ the even numerator in the fraction is $B^2\widetilde h_{rr}-rB\widetilde K'$. The odd field in RW gauge is $Z_-=(2r/L)\sqrt{B/A}\,E_o$. These expressions reduce to the definitions in Eq.~\eqref{eq:master_definition} when $A=B=f$; their covariant orbit form is regular in ingoing coordinates.

At first order the canonical fields are defined by the diagonal transformations in Eq.~(VI.3) and Appendix~C.2 of Ref.~\cite{baseline}. That reference gives the radial coefficients and establishes preservation of the QNM boundary subspaces by the map and its inverse. The transformations have the form
\begin{equation}
 Z_\pm=\left[1+\eps\left(a^{\rm map}_\pm D_{\mathcal G}+b^{\rm map}_\pm\right)\right]\Psi_\pm+O(\eps^2).
 \label{eq:diagonalfieldmap}
\end{equation}

\section{Explicit coupling operators}
\label{app:cross}
With the conventions of Sec.~\ref{sec:master}, set $\mathcal H=2d$ and extract the common factor $r-2$ ($i\ne k$):
\begin{align}
 A_{ik}&=(r-2)\left[\sum_{p=1}^{p_i}a_{ik,p}^{\eta}\eta^{(p)}+\sum_{p=0}^{2}a_{ik,p}^{\gamma}\gamma^{(p)}\right],\\
 B_{ik}&=(r-2)\left[\sum_{p=1}^{3}b_{ik,p}^{\eta}\eta^{(p)}+\sum_{p=0}^{2}b_{ik,p}^{\gamma}\gamma^{(p)}\right],\qquad
 p_-=3,\quad p_+=4.
\end{align}
All unlisted coefficients vanish, including the constant $\eta$ contribution and $b_{+-,4}^{\eta}$. The extracted factor makes horizon regularity manifest. The derivative coupling is frequency independent. The coefficients follow from the source projections \eqref{eq:source_axial} and \eqref{eq:source}, the vacuum reconstruction \eqref{eq:reconstruction_axial}--\eqref{eq:reconstruction}, and the reduction rule \eqref{eq:reduce}.
\subsection{Axial equation}
\textit{$\eta$ response.}
\begin{align}
a_{-+,1}^{\eta}&=- \frac{L^2(L+2)r^3+6L(L+4)r^2-24(L-6)r-288}{4 r^{6} \mathcal H},\qquad b_{-+,1}^{\eta}=\frac{L r + 12}{2 r^{4}} .\\
a_{-+,2}^{\eta}&=\frac{-L (L^{2} - 7 L - 6)r^{3}-30 L (L - 2)r^{2}-12 (19 L - 21)r-648-r^{4} \mathcal H^{2}s^{2}}{2 \mathcal H^{2} r^{5}},\nonumber\\*
b_{-+,2}^{\eta}&=- \frac{L^{2} r^{2} + 13 L r - 6 r + 54}{2 r^{3} \mathcal H} .\\
a_{-+,3}^{\eta}&=- \frac{(r - 2) (L^{2} r^{2} + 2 L r^{2} + 6 L r + 24)}{4 r^{4} \mathcal H},\qquad b_{-+,3}^{\eta}=- \frac{r - 2}{2 r^{2}} .
\end{align}

\textit{$\gamma$ response.}
\begin{align}
a_{-+,0}^{\gamma}&=\frac{L^{2} (L + 2)^{2}r^{4}+4 L^{2} (2 L + 13)r^{3}-36 L (L - 14)r^{2}-288 (3 L - 5)r -2880+4 r^{4} \mathcal H^{2}s^{2}}{4 \mathcal H^{2} r^{7}},\nonumber\\*
b_{-+,0}^{\gamma}&=- \frac{L(L-1)r^2+18Lr+60}{r^{5} \mathcal H} .\\
a_{-+,1}^{\gamma}&=\frac{-L^{2} (L + 2)r^{4}+2 L^{2} (L - 4)r^{3}+12 L (2 L - 9)r^{2}+72 (3 L - 4)r+576 -2 r^{4} \mathcal H^{2}s^{2}}{2 \mathcal H^{2} r^{6}},\nonumber\\*
b_{-+,1}^{\gamma}&=\frac{L(L-2)r^2+18Lr+48}{2 r^{4} \mathcal H} .\\
a_{-+,2}^{\gamma}&=\frac{L^{2} (L + 2)r^{4}-2 L^{2} (L - 1)r^{3}-12 L (L - 3)r^{2}-72 (L - 1)r-144 +2 r^{4} \mathcal H^{2}s^{2}}{4 \mathcal H^{2} r^{5}},\nonumber\\*
b_{-+,2}^{\gamma}&=\frac{L r^{2} - 3 L r - 6}{2 r^{3} \mathcal H} .
\end{align}

\subsection{Polar equation}
\textit{$\eta$ response.}
\begin{align}
a_{+-,1}^{\eta}&=\frac{L (-L(3L^2+18L+32)r^3+24(2L-3)r^2-12(9L-22)r+24r^4s^2-432)}{12 r^{5} \mathcal H^{2}},\nonumber\\*
b_{+-,1}^{\eta}&=\frac{L (L^{2} r + 12 L + 12)}{6 r^{2} \mathcal H^{2}} .\\
a_{+-,2}^{\eta}&=\frac{1}{6 \mathcal H^{2} r^{5}}\Big[\begin{aligned}[t]&2 L^{2} (3 L + 8)r^{4}-L (13 L^{2} + 33 L - 90)r^{3}-6 (L^{2} + 66 L - 18)r^{2}\\ &\quad{}+60 (7 L - 9)r+648+r^{4} \mathcal H (5 L r + 18)s^{2}\end{aligned}\Big],\nonumber\\*
b_{+-,2}^{\eta}&=- \frac{L^3r^3+3L(3L-14)r^2+12(10L-9)r+324}{6 r^{3} \mathcal H^{2}} .\\
a_{+-,3}^{\eta}&=- \frac{L (r - 2) (L^{2} r^{2} + 6 L r^{2} - 12 L r + 12 r - 60)}{12 r^{3} \mathcal H^{2}},\qquad b_{+-,3}^{\eta}=\frac{L (r - 2)}{2 r \mathcal H} .\\
a_{+-,4}^{\eta}&=\frac{L (r - 2)^{2}}{6 r^{2} \mathcal H} .
\end{align}

\textit{$\gamma$ response.}
\begin{align}
a_{+-,0}^{\gamma}&=\frac{L^{2} (L + 2)^{2}r^{4}+4 L^{2} (2 L - 5)r^{3}+36 L (3 L - 4)r^{2}+432 (L - 1)r +864+4 L^{2} r^{6}s^{2}}{4 \mathcal H^{2} r^{7}},\nonumber\\*
b_{+-,0}^{\gamma}&=- \frac{L^2(L-1)r^3+18L^2r^2+72Lr+108}{r^{5} \mathcal H^{2}} .\\
a_{+-,1}^{\gamma}&=- \frac{Lr^2[(L+2)r-2(L+8)+2r^3s^2]+12(2L-3)r+72}{2 r^{6} \mathcal H},\nonumber\\*
b_{+-,1}^{\gamma}&=\frac{L(L-2)r^2+18Lr+36}{2 r^{4} \mathcal H} .\\
a_{+-,2}^{\gamma}&=\frac{L r^{2} - 2 L r + 2 r^{4} s^{2} + 2 r^{2} - 10 r + 12}{4 r^{5}},\qquad b_{+-,2}^{\gamma}=\frac{r - 3}{2 r^{3}} .
\end{align}
\Needspace{7\baselineskip}
\subsection{Reciprocity relations}\label{app:reciprocity}
For the operators in Sec.~\ref{sec:equiv}, the two radial coefficients in Eq.~\eqref{eq:reciprocity} are
\begin{align}\mathfrak q&=\frac{2Lr+9}{3\mathcal H}\eta'+\frac{3}{r\mathcal H}\gamma,\\
\mathfrak t&=-\frac{2L^2r^2+(21j-60)r+90}{6r^2\mathcal H}\eta'-\frac{(r-2)(Lr+9)}{3r\mathcal H}\eta''\nonumber\\*
&\quad{}+\frac{L(j-3)r^2+(12j-18)r+12}{2r^3\mathcal H}\gamma+\frac{Lr^2-3Lr-6}{2r^2\mathcal H}\gamma'.
\end{align}
Using $D^2\psi_-=(V_{-,0}-\omega^2)\psi_-$, the coefficient of $\psi_-$ on the right-hand side is $D^2\mathfrak t+(V_{-,0}-V_{+,0})\mathfrak t+2(D\mathfrak q)(V_{-,0}-\omega^2)+\mathfrak qDV_{-,0}$ and the coefficient of $D\psi_-$ is $2D\mathfrak t+D^2\mathfrak q+(V_{-,0}-V_{+,0})\mathfrak q$. Substituting the explicit coupling coefficients identifies these expressions with $A_{+-}-A_{-+}+DB_{-+}$ and $B_{+-}+B_{-+}$, respectively, establishing Eq.~\eqref{eq:reciprocity} for arbitrary radial response functions.

\Needspace{7\baselineskip}


\begin{thebibliography}{99}
\interlinepenalty=10000
\bibitem{rw} T. Regge and J. A. Wheeler, Stability of a Schwarzschild singularity, \href{https://doi.org/10.1103/PhysRev.108.1063}{Phys. Rev. \textbf{108}, 1063 (1957)}.
\bibitem{zerilli} F. J. Zerilli, Effective potential for even-parity Regge--Wheeler gravitational perturbation equations, \href{https://doi.org/10.1103/PhysRevLett.24.737}{Phys. Rev. Lett. \textbf{24}, 737 (1970)}.
\bibitem{chandra} S. Chandrasekhar, \emph{The Mathematical Theory of Black Holes} (Clarendon Press, Oxford, 1983).
\bibitem{endlich} S. Endlich, V. Gorbenko, J. Huang and L. Senatore, An effective formalism for testing extensions to general relativity with gravitational waves, \href{https://doi.org/10.1007/JHEP09(2017)122}{J. High Energy Phys. \textbf{09}, 122 (2017)}.
\bibitem{ruhdorfer} M. Ruhdorfer, J. Serra and A. Weiler, Effective field theory of gravity to all orders, \href{https://doi.org/10.1007/JHEP05(2020)083}{J. High Energy Phys. \textbf{05}, 083 (2020)}.
\bibitem{cardoso} V. Cardoso, M. Kimura, A. Maselli and L. Senatore, Black holes in an effective field theory extension of general relativity, \href{https://doi.org/10.1103/PhysRevLett.121.251105}{Phys. Rev. Lett. \textbf{121}, 251105 (2018)}; Erratum: \href{https://doi.org/10.1103/PhysRevLett.131.109903}{Phys. Rev. Lett. \textbf{131}, 109903 (2023)}, \href{https://arxiv.org/abs/1808.08962v3}{arXiv:1808.08962v3}.
\bibitem{derham} C. de Rham, J. Francfort and J. Zhang, Black hole gravitational waves in the effective field theory of gravity, \href{https://doi.org/10.1103/PhysRevD.102.024079}{Phys. Rev. D \textbf{102}, 024079 (2020)}.
\bibitem{cano22} P. A. Cano, K. Fransen, T. Hertog and S. Maenaut, Gravitational ringing of rotating black holes in higher-derivative gravity, \href{https://doi.org/10.1103/PhysRevD.105.024064}{Phys. Rev. D \textbf{105}, 024064 (2022)}, \href{https://arxiv.org/abs/2110.11378v2}{arXiv:2110.11378v2}.
\bibitem{cardoso19} V. Cardoso, M. Kimura, A. Maselli, E. Berti, C. F. B. Macedo and R. McManus, Parametrized black hole quasinormal ringdown. I. Decoupled equations for nonrotating black holes, \href{https://doi.org/10.1103/PhysRevD.99.104077}{Phys. Rev. D \textbf{99}, 104077 (2019)}.
\bibitem{mcmanus} R. McManus, E. Berti, C. F. B. Macedo, M. Kimura, A. Maselli and V. Cardoso, Parametrized black hole quasinormal ringdown. II. Coupled equations and quadratic corrections for nonrotating black holes, \href{https://doi.org/10.1103/PhysRevD.100.044061}{Phys. Rev. D \textbf{100}, 044061 (2019)}, \href{https://arxiv.org/abs/1906.05155}{arXiv:1906.05155}.
\bibitem{volkel22a} S. H. V\"olkel, N. Franchini and E. Barausse, Theory-agnostic reconstruction of potential and couplings from quasinormal modes, \href{https://doi.org/10.1103/PhysRevD.105.084046}{Phys. Rev. D \textbf{105}, 084046 (2022)}, \href{https://arxiv.org/abs/2202.08655}{arXiv:2202.08655}.
\bibitem{volkel22b} S. H. V\"olkel, N. Franchini, E. Barausse and E. Berti, Constraining modifications of black hole perturbation potentials near the light ring with quasinormal modes, \href{https://doi.org/10.1103/PhysRevD.106.124036}{Phys. Rev. D \textbf{106}, 124036 (2022)}, \href{https://arxiv.org/abs/2209.10564}{arXiv:2209.10564}.
\bibitem{dcs} V. Cardoso and L. Gualtieri, Perturbations of Schwarzschild black holes in dynamical Chern--Simons modified gravity, \href{https://doi.org/10.1103/PhysRevD.80.064008}{Phys. Rev. D \textbf{80}, 064008 (2009)}; Erratum: \href{https://doi.org/10.1103/PhysRevD.81.089903}{Phys. Rev. D \textbf{81}, 089903 (2010)}, \href{https://arxiv.org/abs/0907.5008}{arXiv:0907.5008}.
\bibitem{liteuk} D. Li, P. Wagle, Y. Chen and N. Yunes, Perturbations of spinning black holes beyond general relativity: Modified Teukolsky equation, \href{https://doi.org/10.1103/PhysRevX.13.021029}{Phys. Rev. X \textbf{13}, 021029 (2023)}.
\bibitem{univteuk} P. A. Cano, K. Fransen, T. Hertog and S. Maenaut, Universal Teukolsky equations and black hole perturbations in higher-derivative gravity, \href{https://doi.org/10.1103/PhysRevD.108.024040}{Phys. Rev. D \textbf{108}, 024040 (2023)}, \href{https://arxiv.org/abs/2304.02663}{arXiv:2304.02663}.
\bibitem{cano23} P. A. Cano, K. Fransen, T. Hertog and S. Maenaut, Quasinormal modes of rotating black holes in higher-derivative gravity, \href{https://doi.org/10.1103/PhysRevD.108.124032}{Phys. Rev. D \textbf{108}, 124032 (2023)}, \href{https://arxiv.org/abs/2307.07431v2}{arXiv:2307.07431v2}.
\bibitem{cano24} P. A. Cano, L. Capuano, N. Franchini, S. Maenaut and S. H. V\"olkel, Higher-derivative corrections to the Kerr quasinormal mode spectrum, \href{https://doi.org/10.1103/PhysRevD.110.124057}{Phys. Rev. D \textbf{110}, 124057 (2024)}, \href{https://arxiv.org/abs/2409.04517}{arXiv:2409.04517}.
\bibitem{canolove} P. A. Cano, Love numbers beyond GR from the modified Teukolsky equation, \href{https://doi.org/10.1007/JHEP07(2025)152}{J. High Energy Phys. \textbf{07}, 152 (2025)}.
\bibitem{canodavid} P. A. Cano and M. David, Isospectrality in effective field theory extensions of general relativity, \href{https://doi.org/10.1103/PhysRevLett.134.191401}{Phys. Rev. Lett. \textbf{134}, 191401 (2025)}.
\bibitem{silva24} H. O. Silva, G. Tambalo, K. Glampedakis, K. Yagi and J. Steinhoff, Quasinormal modes and their excitation beyond general relativity, \href{https://doi.org/10.1103/PhysRevD.110.024042}{Phys. Rev. D \textbf{110}, 024042 (2024)}.
\bibitem{silva26} H. O. Silva, G. Tambalo, K. Glampedakis and K. Yagi, Quasinormal modes and their excitation beyond general relativity. II. Isospectrality loss in gravitational waveforms, \href{https://doi.org/10.1103/lgfg-lvjn}{Phys. Rev. D \textbf{113}, 084012 (2026)}.
\bibitem{nakashi26} K. Nakashi, M. Kimura, H. Motohashi and K. Takahashi, Probing higher curvature gravity via ringdown with overtones, \href{https://doi.org/10.1103/gv7l-hr54}{Phys. Rev. D \textbf{113}, 104026 (2026)}.
\bibitem{waveforms26} P. A. Cano, F. Fucito, J. F. Morales and A. Ruip\'erez, Gravitational waveforms from binaries in higher-derivative gravity, \href{https://doi.org/10.1103/c6w8-zxbt}{Phys. Rev. D \textbf{114}, 104048 (2026)}, \href{https://arxiv.org/abs/2606.07070}{arXiv:2606.07070}.
\bibitem{ringdown26} X.-H. Feng and J. Peng, What Schwarzschild ringdown can and cannot reveal about gravity, \href{https://arxiv.org/abs/2611.40829}{arXiv:2611.40829 [gr-qc]} (2026).
\bibitem{baseline} J. Peng and X.-H. Feng, Universal master equations for Schwarzschild perturbations in higher-curvature EFTs, \href{https://arxiv.org/abs/2612.05362v1}{arXiv:2612.05362v1 [gr-qc]} (2026).
\bibitem{darboux} K. Glampedakis, A. D. Johnson and D. Kennefick, Darboux transformation in black hole perturbation theory, \href{https://doi.org/10.1103/PhysRevD.96.024036}{Phys. Rev. D \textbf{96}, 024036 (2017)}, \href{https://arxiv.org/abs/1702.06459}{arXiv:1702.06459}.
\bibitem{criado19} J. C. Criado and M. P\'erez-Victoria, Field redefinitions in effective theories at higher orders, \href{https://doi.org/10.1007/JHEP03(2019)038}{J. High Energy Phys. \textbf{03}, 038 (2019)}.
\bibitem{zakhary} E. Zakhary and C. B. G. McIntosh, A complete set of Riemann invariants, \href{https://doi.org/10.1023/A:1018851201784}{Gen. Relativ. Gravit. \textbf{29}, 539 (1997)}.
\bibitem{moncrief} V. Moncrief, Gravitational perturbations of spherically symmetric systems. I. The exterior problem, \href{https://doi.org/10.1016/0003-4916(74)90173-0}{Ann. Phys. (N.Y.) \textbf{88}, 323 (1974)}.
\bibitem{mp} K. Martel and E. Poisson, Gravitational perturbations of the Schwarzschild spacetime: a practical covariant and gauge-invariant formalism, \href{https://doi.org/10.1103/PhysRevD.71.104003}{Phys. Rev. D \textbf{71}, 104003 (2005)}, \href{https://arxiv.org/abs/gr-qc/0502028}{arXiv:gr-qc/0502028}.
\bibitem{parker} L. Parker and J. Z. Simon, Einstein equation with quantum corrections reduced to second order, \href{https://doi.org/10.1103/PhysRevD.47.1339}{Phys. Rev. D \textbf{47}, 1339 (1993)}.
\end{thebibliography}
\end{document}